\documentclass[aps,prl,reprint,superscriptaddress,longbibliography,nofootinbib]{revtex4-2}

\usepackage{amsfonts,amssymb,amsmath}
\usepackage{graphicx}
\usepackage{tikz}
\usepackage[colorlinks=true,linkcolor=blue,citecolor=blue,urlcolor=blue]{hyperref}

\DeclareMathOperator{\Tr}{Tr}
\newcommand{\Op}{{\mathcal O}}
\newcommand{\R}{\mathbb{R}}
\newcommand{\cK}{\mathcal K}
\newcommand{\cL}{\mathcal L}

\begin{document}

\title{Krylov holography}

\author{Anatoly Dymarsky}
\affiliation{Department of Physics and Astronomy, \\ University of Kentucky, Lexington, KY 40506 USA}

\begin{abstract}
For holographic theories with a classical bulk dual, we formulate the Krylov method directly in the bulk. The counterparts of the Krylov basis operators are solutions of the bulk wave equation, equipped with the Klein--Gordon scalar product. The resulting Lanczos algorithm in the bulk yields the same Lanczos coefficients $b_n$ as in the boundary theory. Conversely, for a wide class of thermal two-point functions, even when the original system is not holographic, we define an effective $1+1$ dimensional bulk description that reproduces the same $b_n$. For genuine large $N$ holographic systems it coincides with the true bulk dual after dimensional reduction.
We then proceed to interpret Krylov complexity holographically, and show that for bulk geometries with a horizon, in the geodesic approximation, its late-time growth is given by the temporal momentum of an infalling particle. We also show that in such geometries the Krylov exponent is always maximal, and derive an analytic expression for the prefactor of the exponential growth.
\end{abstract}

\maketitle

\textit{Introduction.}---The Krylov method is a way to analyze quantum autocorrelation functions by reformulating them in terms of a quantum particle hopping on a ``Krylov chain''~\cite{ViswanathMuller,Parker:2018yvk}. It has attracted considerable attention as a probe of quantum chaos~\cite{Dymarsky:2019elm,Balasubramanian:2022tpr}, and as a way to quantify operator growth through Krylov complexity~\cite{Parker:2018yvk}. In particular,  Krylov complexity, which is a property of the two-point function, is conjectured to bound the quantum Lyapunov exponent governing the growth of out-of-time-order correlators~\cite{Parker:2018yvk,Avdoshkin:2019trj,Gu:2021xaj}.  The range of applications of the Krylov method continues to grow rapidly~\cite{Nandy:2024evd,Rabinovici:2025otw,Jeong:2026gdc}.

In holographic large $N$ theories, thermal two-point functions of local operators are known to be useful probes of bulk physics~\cite{Kraus:2002iv,Fidkowski:2003nf,Festuccia:2005pi,Dodelson:2023vrw,Dodelson:2023nnr,Ceplak:2024bja,Afkhami-Jeddi:2025wra,Dodelson:2025jff,Hartnoll:2026vhu}. We would like to apply the Krylov method to holographic two-point functions to develop new ways to probe black hole physics, paving the way to ``Krylov bulk reconstruction.'' A complementary idea, put forward in~\cite{Dodelson:2025rng}, is that a quantum chaotic system need not be holographic to admit an effective bulk description, with the latter emerging from the one-dimensional Krylov chain itself. 

In this Letter, we take the first steps toward Krylov bulk reconstruction by formulating the Krylov method directly in the bulk, for thermal two-point functions that admit an effective description in terms of a scalar field. We then close the loop by reconstructing the effective $1+1$ dimensional bulk for a sufficiently generic two-point function. Finally, we give a bulk interpretation of Krylov complexity and provide an analytic expression for its leading growth. We show that, in the geodesic approximation, the late-time growth is governed by the temporal momentum of an infalling particle near the black hole horizon.

\textit{Krylov method in the bulk.}---We start with the thermal two-point function in the Wightman ordering, 
\begin{equation}
\label{2pt}
C(t)=\Tr\big(\rho^{1/2}\,\Op(t)\,\rho^{1/2}\,\Op\big)=\int_{-\infty}^\infty\frac{d\omega}{2\pi}\,e^{-i\omega t}f^2(\omega),
\end{equation}
where $\rho=e^{-\beta H}/Z$ is the Gibbs state and $\Op$ is a Hermitian operator. As an example, the reader can keep in mind a holographic field theory with a local $\Op$.
The Krylov space is the span of $\Op$ together with all its time derivatives. It is equipped with the scalar product
\begin{equation}
\label{sp}
(X|Y)\equiv\Tr\big(\rho^{1/2}\,X^\dagger\rho^{1/2}\,Y\big),
\end{equation}
so that $C(t)=(\Op|\Op(t))$. We normalize $\Op$ such that $C(0)=1$. Starting from this data, the Lanczos algorithm defines an orthonormal basis $\Op_n$
and Lanczos coefficients $b_n$ \cite{Parker:2018yvk}.

We assume the theory in question is holographic in the sense that \eqref{2pt} is described by a scalar field in an effective $1+1$ dimensional bulk,
\begin{equation}
\label{bulkeq}
\big(\partial_t^2-\partial_z^2+V(z)\big)\Psi(t,z)=0 .
\end{equation}
Here $z\geq 0$ is the tortoise coordinate, with the boundary at $z=0$ where
$V\simeq(\nu^2-\frac14)/z^2$, $\nu>0$, and $\Delta=\nu+\frac12$ is the dimension of $\Op$, defined by the order of the singularity, $C\sim(t\mp i\beta/2)^{-2\Delta}$.
The region $z\to\infty$ is either a
horizon, whenever $V$ decays exponentially, or a horizonless asymptotic region. In top-down holographic systems this
effective description normally emerges from dimensional reduction, see Appendix B. Appendix A contains explicit examples, including the
AdS black brane geometry. The standard holographic dictionary~\cite{Festuccia:2005pi,Son:2002sd,Dymarsky:2021bjq} relates the regular 
solutions of \eqref{bulkeq}  $\Psi=e^{-i\omega t}\psi_\omega(z)$, with $\psi_\omega\simeq z^\Delta$ at $z\to0$ and $\psi_\omega\simeq a(\omega)e^{-i\omega z}+{\rm c.c.}$ at $z\to\infty$
to the two-point function \eqref{2pt} via 
\begin{equation}
\label{f2}
f^2(\omega)=\frac{\kappa}{\omega|a(\omega)|^2\sinh(\beta\omega/2)}.
\end{equation}
Here  $\kappa$ is a normalization constant  fixed by the value of $C(0)$. The boundary and bulk operators are
related by the HKLL formula~\cite{Hamilton:2005ju,Hamilton:2006az,Papadodimas:2012aq}
\begin{equation}
\label{HKLL}
\hat\phi(t,z)=\int\frac{d\omega}{2\pi}\,e^{-i\omega t}\,\psi_\omega(z)\,\Op_\omega,\quad
\Op_\omega=\int dt\,e^{i\omega t}\Op(t).
\end{equation}
The bulk field \eqref{HKLL} acts on the boundary Hilbert space, solves \eqref{bulkeq}, and
$\hat\phi\to z^\Delta\Op(t)$ at $z\to0$.

To define the Krylov space directly in the bulk, we assign to any operator $X$ from the Krylov space of $\Op$  a solution of
\eqref{bulkeq},
\begin{eqnarray}
\Psi_X(t,z)&=&\Tr\big(\rho^{3/4}\,\hat\phi(t,z)\,\rho^{1/4}\,X\big)\ .
\label{map}
\end{eqnarray}
The standard boundary Liouvillian acts on $\Psi_X$ as the time derivative, $\Psi_{X(t_0)}(t,z)=\Psi_X(t-t_0,z)$. The original operator $\Op$ is mapped
to $\Psi_0\equiv\Psi_\Op=\cK(t+i\beta/4,z)$, where
\begin{eqnarray}
\nonumber
\cK(t,z)&\equiv&\Tr\big(\rho^{1/2}\hat\phi(t,z)\rho^{1/2}\Op\big)\\
&=&\int\frac{d\omega}{2\pi}\,e^{-i\omega t}f^2\psi_\omega\xrightarrow{z\to0}z^{\Delta}C(t)
\label{K}
\end{eqnarray}
is the analytically continued Euclidean bulk-to-boundary propagator, $\cK(t,z)=\cK_E(\beta/2+it,z)$. We stress that
$\cK$, and hence $\Psi_0$, are 
defined by $V$ and $\beta$ alone, without any direct reference to the boundary, 
\begin{equation}
\cK=\kappa\int\frac{d\omega}{2\pi}e^{-i\omega t}{\psi_\omega \over \omega|a|^2\sinh(\beta\omega/2)}.
\end{equation}

The complex-valued solutions $\Psi_X$ of \eqref{bulkeq} corresponding to Hermitian $X$ form a real vector space, equipped with the Klein--Gordon scalar product
\begin{equation}
\label{KG}
\langle\Psi_X|\Psi_Y\rangle={\rm Re}\Big[i\!\int_0^\infty\!dz\,\big(\Psi_X^*\dot\Psi_Y-\dot\Psi_X^*\Psi_Y\big)\Big]=2\kappa\,(X|Y).
\end{equation} 
It matches the scalar product \eqref{sp} of the
field theory, up to an overall normalization. Therefore, for any effective holographic system described by
\eqref{bulkeq}, the Lanczos algorithm applied to $\Psi_0=\cK(t+i\beta/4,z)$, together with the scalar product
\eqref{KG}, 
\begin{equation}
\label{bulkLanczos}
b_{n+1}\Psi_{n+1}=-\partial_t\Psi_n+b_n\Psi_{n-1},\qquad\langle\Psi_n|\Psi_m\rangle=2\kappa\,\delta_{nm},
\end{equation}
yields the same Lanczos coefficients $b_n$ as in the boundary theory. The functions $\Psi_n=\Psi_{\Op_n}$ are the bulk
counterparts of the normalized Hermitian Krylov basis, and $\Psi_0(t-t_0,z)=\sum_n\varphi_n(t_0)\Psi_n(t,z)$. This completes the Krylov space construction in the bulk. 

\begin{figure}[t]
\centering
\begin{tikzpicture}[scale=1.0,>=stealth]
\begin{scope}
\draw[thick] (-1.15,-1.25) -- (-1.15,1.25);
\draw[thick] (1.15,-1.25) -- (1.15,1.25);
\draw[gray] (-1.15,-1.15) -- (1.15,1.15);
\draw[gray] (-1.15,1.15) -- (1.15,-1.15);
\draw[dashed] (-1.15,0) -- (1.15,0);
\draw[red,thick] plot[smooth] coordinates {(-1.15,-0.504) (-1.094,-0.502) (-1.011,-0.493) (-0.895,-0.468) (-0.804,-0.440) (-0.678,-0.390) (-0.505,-0.304) (-0.275,-0.172) (0.000,0.000) (0.275,0.172) (0.505,0.304) (0.678,0.390) (0.804,0.440) (0.895,0.468) (1.011,0.493) (1.094,0.502) (1.15,0.504)};
\draw[blue,thick,->] plot[smooth] coordinates {(-0.504,-1.149) (-0.494,-1.015) (-0.476,-0.923) (-0.448,-0.826) (-0.409,-0.723) (-0.359,-0.611) (-0.297,-0.491) (-0.223,-0.360) (-0.139,-0.220) (-0.047,-0.074) (0.000,0.000) (0.047,0.074) (0.139,0.220) (0.223,0.360) (0.297,0.491) (0.359,0.611) (0.409,0.723) (0.448,0.826) (0.476,0.923) (0.494,1.015) (0.504,1.149)};
\fill[red] (1.15,0.504) circle (1.4pt); \fill[red] (-1.15,-0.504) circle (1.4pt);
\node[right] at (1.17,0.504) {\small $t$};
\node[left] at (-1.17,-0.504) {\small $-t$};
\node at (0.85,-0.3) {\small $R$};
\node at (-0.85,0.3) {\small $L$};
\node[above] at (0.62,-0.02) {\small $\Sigma$};
\node at (-1.55,1.25) {(a)};
\end{scope}
\begin{scope}[xshift=4.35cm]
\fill[gray!15] (-1.15,0) arc (180:360:1.15) -- cycle;
\draw[thick] (0,0) circle (1.15);
\draw[dashed] (-1.15,0) -- (1.15,0);
\draw[blue,thick,densely dotted] (0,-1.15) -- (0,1.15);
\fill (0,-1.15) circle (1.6pt);
\node[below] at (0,-1.17) {\small $S$};
\fill[white] (1.15,0) circle (1.6pt); \draw (1.15,0) circle (1.6pt);
\fill[white] (-1.15,0) circle (1.6pt); \draw (-1.15,0) circle (1.6pt);
\node[right] at (1.17,0) {\small $R$};
\node[left] at (-1.17,0) {\small $L$};
\node[above] at (0.45,0) {\small $\Sigma$};
\node[above] at (0,1.17) {\small $N$};
\draw[->] (1.38,0.25) arc (10:60:1.45);
\node at (1.35,0.95) {\small $t_E$};
\node at (-1.35,1.25) {(b)};
\end{scope}
\end{tikzpicture}
\caption{(a) Lorentzian two-sided geometry, global AdS$_2$ or the Kruskal extension in general. The horizons are the
gray lines inclined at $45^\circ$. Dashed horizontal line: the Cauchy slice $\Sigma$ at $t=0$. Red: the spacelike geodesic connecting the boundary points $t$ and $-t$, the image of $\Sigma$ under the boost.
Blue: the timelike worldline obtained by continuing the $S$--$N$ geodesic of (b) to Lorentzian signature and evolving it with Lorentzian time $t$, i.e.\ boosting it with rapidity $2\pi t/\beta$.
(b) Euclidean section: the disk, with the Euclidean time $t_E\sim t_E+\beta$ playing the role of the angular coordinate. The
horizontal slice $\Sigma$ (dashed), located at $t_E=0$ and $t_E=\beta/2$, connects the two boundaries $R$ and $L$. The sources of the Euclidean bulk-to-boundary propagator $\cK_E$, of
$\cK(t,z)=\cK_E(\beta/2+it,z)$, and of $\Psi_0=\cK(t+i\beta/4,z)$, the bulk counterpart of $\Op$, sit at $R$, at $L$, and at the
``south pole'' $S$, respectively. The path integral over the lower half-disk prepares the state on $\Sigma$.}
\label{fig:geometry}
\end{figure}
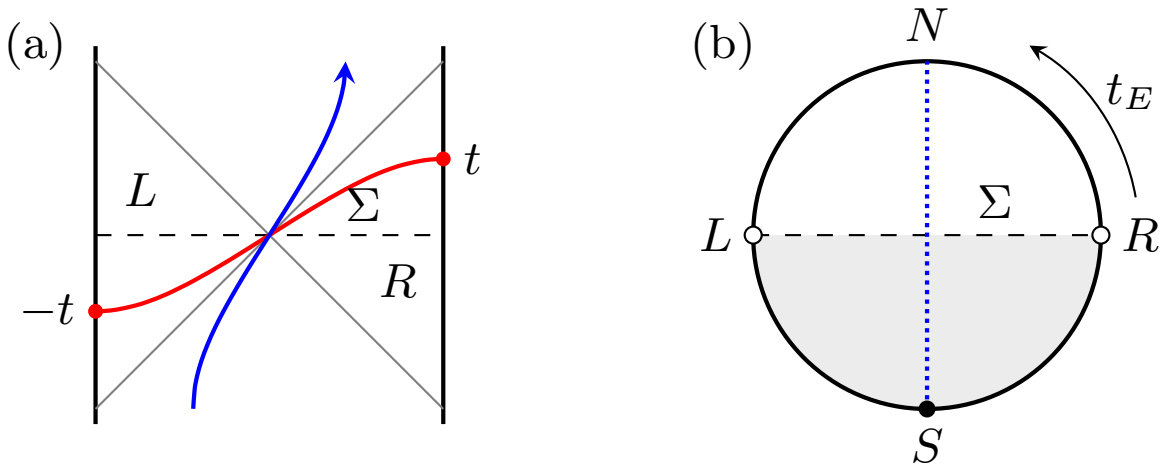

The origin of the scalar product \eqref{KG} is the Klein--Gordon product on a full Cauchy slice of the two-sided geometry, illustrated in Fig.~\ref{fig:geometry}(a), see Appendix B for details.
It is manifestly time-independent. Starting from $\Psi^R\equiv \Psi$,
the left-exterior values are obtained by continuation, $\Psi^L(t,z)=\Psi^R(t-i\beta/2,z)$, such that for Hermitian operators $\Psi^L=(\Psi^R)^*$. The source of the bulk-to-boundary propagator $\cK$ sits on the left boundary, and therefore $\cK$ is smooth in the right exterior. The seed $\Psi_0$ is
shifted by a further $i\beta/4$, hence $\Psi_0$ corresponds to the state $|\Op\big)=\rho^{1/4} \Op \rho^{1/4}$ in the thermofield double Hilbert space, while the scalar product \eqref{sp} is the standard scalar product in that Hilbert space. The operator sits at the ``south pole'' of the Euclidean section, a quarter of the
thermal circle away from both boundaries, and the Euclidean path integral over the lower half prepares the state on
$\Sigma$, see Fig.~\ref{fig:geometry}(b).

The simplest explicit example of this construction is given by a 2d CFT on an infinite line, with a local $\Op$ at $x=0$. Then
$C(t)=\cosh^{-2\Delta}(\pi t/\beta)$ and the dual geodesic lies within the AdS$_2$ slice inside the planar BTZ geometry. The exact bulk equation reduces to a scalar in AdS$_2$, with
$V=\Delta(\Delta-1)(2\pi/\beta)^2/\sinh^2(2\pi z/\beta)$. The two-sided geometry is global AdS$_2$, and $\Sigma$ is
its global Cauchy slice. In global coordinates $(\tau,R)$, with the global time $\tau$ dimensionless,
$\Psi_0=2^\Delta e^{-i\Delta\tau}\cosh^{-\Delta}R$ (for $\beta=2\pi$) is the lowest-weight state of global AdS$_2$. It is the state
created by $\Op$ at the south pole, i.e.\ the bulk counterpart of the operator-state map. The Krylov space is the
corresponding discrete-series representation of $SL(2,\R)$, with $b_n=\frac\pi\beta\sqrt{n(n+2\Delta-1)}$
\cite{Jeong:2026iac}. The Lanczos algorithm in the bulk with this $V$ reproduces the $b_n$ found directly from $C(t)$~\cite{Dymarsky:2021bjq}.

\textit{Effective bulk from the two-point function.}---An insightful idea of~\cite{Dodelson:2025rng} is that the
Krylov method provides an effective holographic description of systems that are not necessarily holographic, provided
their Lanczos coefficients grow linearly. In the continuum limit $n\to\infty$ the motion of a particle on the Krylov chain becomes wave
propagation in an effective bulk with a horizon. A conceptually similar development~\cite{Nebabu:2023iox,Nebabu:2026lmn} starts with a
fermionic two-point function and defines an effective $1+1$ dimensional bulk. 

Here we develop the idea of~\cite{Dodelson:2025rng} further 
and assign to any two-point function from a wide class an
effective \emph{continuous} bulk description in the sense of \eqref{bulkeq}.

Our approach is similar to~\cite{Fan:2023bsz,Fan:2025fxt}, which use the inverse scattering method to reconstruct the bulk black hole geometry from the boundary two-point function. The relation between our construction and the discrete bulk of~\cite{Dodelson:2025rng} is elucidated in Appendix D.

We consider $C(t)$ analytic in the strip $|{\rm Im}\,t|<\beta/2$, with power-law singularities
$C\sim(t\mp i\beta/2)^{-2\Delta}$ at its edges~\cite{Dymarsky:2021bjq}. We also assume that the spectrum is continuous, that $b_n=\pi n/\beta+o(n)$, and that
$f^2\sinh(\beta\omega/2)\propto\omega^{2\Delta-1}$ at large $\omega$. Starting from the boundary two-point function, we use the inverse scattering
method~\cite{GelfandLevitan1951,ChadanSabatier} to reconstruct the potential $V(z)$ that yields $C(t)$ back through
\eqref{f2}.

By \eqref{f2}, the two-point function determines the spectral measure of the half-line problem \eqref{bulkeq},
$d\mu=d\omega/(2\pi|a|^2)=\omega\sinh(\beta\omega/2)f^2d\omega/(2\pi\kappa)$, $\omega>0$. We compare it with the measure
$d\mu_0=\omega^{2\nu+1}d\omega/(4^\nu\Gamma(\nu+1)^2)$ of the reference potential $V_0=(\nu^2-\frac14)/z^2$, which has the same behavior near the boundary.
The regular solutions for $V_0$ are $\psi^0_\omega=\sqrt z\,(2/\omega)^\nu\Gamma(\nu+1)J_\nu(\omega z)$, where $J_\nu$ is the Bessel function. The Gel'fand--Levitan equation~\cite{GelfandLevitan1951}
\begin{eqnarray}
\nonumber
&&\mathsf K(x,y)+F(x,y)+\int_0^x\!\mathsf K(x,s)F(s,y)\,ds=0,\ \ y<x,\\
&&F(x,y)=\int_0^\infty\psi^0_\omega(x)\psi^0_\omega(y)\,(d\mu-d\mu_0),
\label{GL}
\end{eqnarray}
then gives $V(z)=V_0(z)+2\frac{d}{dz}\mathsf K(z,z)$. The constant $\kappa$ is fixed by requiring $d\mu/d\mu_0\to1$ at large $\omega$.
This construction is formal: we do not prove that the assumptions above are sufficient for the existence of $V$. If $V$ exists, it is unique. It has no bound states, since the measure $d\mu$ is continuous.

Together with the previous section, the construction of $V(z)$ from $C(t)$  closes the
loop: the two-point function determines the bulk, and the Lanczos algorithm in the bulk reproduces the boundary $b_n$.

A simple explicit example is a $d$-dimensional free scalar $\Op(t)=\varphi(t,\vec{0})$ of mass $m$. Its effective bulk is
literally the radial direction of space, $z=r$, and $V=\frac{(d-2)(d-4)}{4z^2}+m^2$ is the $s$-wave centrifugal term
plus the mass. (For potentials approaching a constant at infinity, $V\to m^2$, one replaces $\omega|a|^2\to k|a|^2$ in \eqref{f2}, with $|k|=\sqrt{\omega^2-m^2}$. The expression for $d\mu$ in terms of $f^2$ remains the same.)
The potential does not depend on $\beta$ and there is no horizon. (The exception is $d=4$, $m=0$, when $V=0$ is also the AdS$_2$ potential with $\Delta=1$.)

For potentials with a horizon, $V(z)\sim v e^{-2\alpha z}$, the decay exponent $\alpha$
is determined by the analytic properties of $1/f^2$~\cite{ChadanSabatier}. Suppose that $1/f^2$ is analytic in the strip $|{\rm Im}\,\omega|\leq2\pi/\beta$, does not vanish at $\omega=\pm2\pi i/\beta$, and has the same large-$\omega$ behavior throughout the strip as on the real axis. Then $V\propto e^{-4\pi z/\beta}$, i.e.~there is a horizon at inverse temperature $\beta$. If $1/f^2$ is analytic only in a narrower strip $|{\rm Im}\,\omega|<\sigma$, the potential still decays exponentially, but slower, with the exponent $2\sigma$.
The poles of $f^2$ in the lower half-plane are the quasinormal modes (QNMs). In the absence of other singularities of $f^2$ they control the exponential decay of $C(t)$.

Now consider horizonless bulks without bound states. When $V\to m^2$ there is a gap, $f^2=0$ for $|\omega|<m$. When $V\simeq\ell(\ell+1)/z^2$, with $\ell>-\frac12$ and $\ell\neq0$, we have $f^2\propto|\omega|^{2\ell}$ at small $\omega$. In both cases we expect $b_n$ to be staggered. The
staggering is persistent when there is a gap and decays logarithmically otherwise, in agreement with the examples considered in~\cite{Dymarsky:2021bjq,Avdoshkin:2022xuw,Camargo:2022rnt,Hadad:2026cpl}. For an algebraic approach, which relates the presence of a horizon in large $N$ theories to the properties of the spectral function, see~\cite{Gesteau:2024rpt}.

The relation between the horizon and the absence of staggering can be made precise. In Appendix E we show that whenever $V$ decays at large $z$
at least as fast as $e^{-4\pi z/\beta}$, asymptotically
\begin{equation}
\label{bnhor}
b_n=\frac\pi\beta\sqrt{n(n+2\Delta-1)}+o(1).
\end{equation}
Conversely, we expect a horizon whenever $b_n$ admit a large-$n$ expansion in
inverse powers of $n$, common to even and odd $n$. The absence of persistent staggering alone is not sufficient: staggering
that decays as $b_{\rm odd}-b_{\rm even}\propto n^{-2a}$ corresponds to $V\propto e^{-4\pi a z/\beta}$, which for $a<1$ is not
a smooth horizon at temperature $1/\beta$. We note that the horizon geometry is sensitive to all $b_n$, not just to their asymptotic behavior. We illustrate this point with an explicit example in Appendix~C. For the discussion of the near-horizon geometry in the fermionic case see~\cite{Nebabu:2026lmn}.

\textit{Holographic Krylov complexity.}---Krylov complexity, introduced in~\cite{Parker:2018yvk}, has attracted a lot of
attention recently, together with its cousin, spread complexity~\cite{Balasubramanian:2022tpr}. In double-scaled SYK,
spread complexity of the thermofield double state was identified with the length of the two-sided wormhole in the bulk~\cite{Lin:2022rbf,Rabinovici:2023yex,Heller:2024ldz}, and this
identification was extended to operator Krylov complexity in DSSYK in~\cite{Ambrosini:2024sre}. In a parallel development, building on~\cite{Susskind:2018tei,Barbon:2019tuq}, the growth rate of Krylov complexity was proposed to be related to the proper radial momentum of an infalling particle~\cite{Caputa:2024sux,Fan:2024iop,He:2024pox}.
Below we clarify the holographic meaning of
Krylov complexity for both genuine holographic systems and those with an effective $1+1$ dimensional bulk.

A convenient starting point is exact AdS$_2$, e.g.\ the two-dimensional slice $x=0$ of the planar BTZ black hole dual to a 2d CFT on an infinite line at finite
temperature. In this case the Krylov complexity operator $\hat K$,
\begin{equation}
K(t)=\big(\Op(t)|\hat K|\Op(t)\big),\qquad K_{nm}=n\,\delta_{nm},
\end{equation}
is the shifted generator of the global AdS$_2$ time  $i\partial_\tau$, which has the eigenvalues
$n+\Delta$, so $\hat K=i\partial_\tau-\Delta$~\cite{Jeong:2026iac,Alishahiha:2026ifo,Li:2025fqz,Li:2026pdh,Caputa:2021sib}. On the Cauchy slice $t=0$  the global time Killing vector is
$\partial_\tau=\frac\beta{2\pi}\cosh(2\pi z/\beta)\,\partial_t$. Accordingly, 
\begin{equation}
\label{Kbulk}
\begin{split}
&K_{\rm bulk}(t)=\frac{\beta}{4\pi\kappa}\int_0^\infty\!dz\,\cosh\!\Big(\frac{2\pi z}{\beta}\Big){\mathcal E}\\
&{\mathcal E}=|\partial_t\Psi_0|^2+|\partial_z\Psi_0|^2+V\,|\Psi_0|^2,
\end{split}
\end{equation}
with $K_{\rm bulk}=K+\Delta=\Delta\cosh(2\pi t/\beta)$
 and $K=2\Delta\sinh^2(\pi t/\beta)$.
For large $z$ the potential in \eqref{bulkeq} can be neglected, yielding the standard 2d wave equation. Hence for sufficiently large times the energy density ${\mathcal E}$ moves towards the horizon with the
speed of light, $z\simeq t$, and the weight $\cosh(2\pi z/\beta)$ turns this into the exponential growth of Krylov complexity,  $K(t)\sim e^{2\pi t/\beta}$.

For any other geometry with a horizon, but without exact $SL(2,\R)$ symmetry, there is no geometric closed-form expression for $K(t)$ in the
bulk. Yet, as far as the growth rate is concerned, the original expression \eqref{Kbulk} remains valid. To see that,
define the matrix
\begin{equation}
\label{Knm}
\begin{split}
K^{\rm bulk}_{nm}=&\frac{\beta}{4\pi\kappa}{\rm Re}\!\int_0^\infty\!dz\cosh\!\Big(\frac{2\pi z}{\beta}\Big)\\
&\times\big[\dot\Psi_n^*\dot\Psi_m+\Psi_n'^*\Psi_m'+V\Psi_n^*\Psi_m\big]_{t=0},
\end{split}
\end{equation}
so that $K_{\rm bulk}(t)=\sum_{n,m}\varphi_n^*(t)\varphi_m(t)K^{\rm bulk}_{nm}$. The real part accounts for the left exterior, where
$\Psi_n^L=(\Psi_n^R)^*$. In AdS$_2$, $K^{\rm bulk}_{nm}=(n+\Delta)\delta_{nm}$. For other geometries with a horizon $K^{\rm bulk}_{nn}\simeq n$ at large $n$. We explain this in Appendix D using the WKB approximation. In
Appendix E we give a rigorous proof that, under the technical assumptions listed there,
\begin{equation}
\label{deltaK}
K^{\rm bulk}_{nm}=(n+\Delta)\,\delta_{nm}+\delta K_{nm},
\end{equation}
where $\delta K$ is a compact, and hence bounded, operator.
Without a horizon $K_{\rm bulk}-K$ is not necessarily bounded; see examples in Appendix A.

Geometries with a horizon lead to the smooth universal behavior of the Lanczos coefficients \eqref{bnhor}, which results in the universal
exponential growth of Krylov complexity. In Appendix E we show that
\begin{equation}
\label{Kgrowth}
\begin{split}
&K(t)=A\,e^{2\pi t/\beta}-\Delta+o(1),\\
&A=\frac{\beta\kappa}{8\pi^2}\int_{-\infty}^\infty\frac{d\omega}{\cosh(\beta\omega/2)\,|a(\omega+i\pi/\beta)|^2},
\end{split}
\end{equation}
where $a(\omega)$ is analytically continued to the upper half-plane. In AdS$_2$ this readily gives $A=\Delta/2$. 
An analogous expression for the
coefficient of the linear late-time growth for systems with a bounded support of $f^2$ was recently given in~\cite{Chakraborty:2026krylov}.  A WKB approximation for $A$ is given in Appendix D.

The same universal exponential growth of Krylov complexity can be readily deduced using the geodesic approximation.

\textit{Geodesic approximation and the proper momentum prescription.} --- When $\Delta\gg1$ and $V\simeq\Delta^2\, U(z)$,
as for a heavy bulk field, the bulk dynamics is captured by the geodesic approximation. Solutions take the eikonal form
$\Psi\simeq e^{-\Delta\ell}$, where $\ell$ obeys the Hamilton-Jacobi equation $(\partial_z\ell)^2-(\partial_t\ell)^2=U$. Here $\ell$ is the
geodesic length in the effective metric $ds^2=U(z)(-dt^2+dz^2)$. 
In particular, the bulk-to-boundary propagator is
$\cK(t,z)\simeq e^{-\Delta\ell(t,z)}$, with $\ell$ the renormalized length of the geodesic from the source on the left
boundary to the bulk point $(t,z)$. When the point approaches the right boundary $z\to0$,  this gives the Wightman function \eqref{2pt}, with $\ell$  being the renormalized length of the (possibly complex)
geodesic connecting the two boundaries of the two-sided black hole geometry~\cite{Fidkowski:2003nf,Festuccia:2005pi},
\begin{equation}
C(t)=e^{-\Delta\ell(t)} .
\end{equation}
In AdS$_2$ the geodesic approximation is exact with  $e^{-\ell(t,z)}=2\sinh z/(\cosh z+\cosh t)$ for $\beta=2\pi$.

In this approximation, to leading order, $K_{\rm bulk}$ is given by the momentum conjugate to the global time, $K_{\rm bulk}(t)\simeq P_\tau$ of the timelike geodesic, the Lorentzian continuation of the $S$--$N$ geodesic boosted by $t$, at the point where it crosses $\Sigma$.
Indeed, the bulk dual of $\Op(t)$ is  $\Psi_{\Op(t)}\simeq e^{-\Delta\ell_0}$, where $\ell_0(t',z)=\ell(t'-t+i\beta/4,z)$ is the complex length of the
geodesic connecting the south pole $S$ with the point $(t'-t,z)$. It satisfies $g^{\mu\nu}\partial_\mu \ell_0 \partial_\nu \ell_0=1$, and its gradient defines the momentum $P_\mu=-i\Delta\,\partial_\mu\ell_0$. 
The momentum is real and timelike along the Lorentzian continuation of the Euclidean geodesic connecting \(S\) and \(N\), boosted by $t$ and shown as the blue curve in Fig.~\ref{fig:geometry}(a). There could be several such geodesics, and  the dominant one(s) need not pass through the center of the Euclidean disk (such geodesics are not shown in Fig.~\ref{fig:geometry}). In the geodesic approximation, the integral \eqref{Kbulk} localizes at the intersection of the corresponding boosted worldline with \(\Sigma\), where $i\partial_\tau\Psi_{\Op(t)}\simeq P_\tau\Psi_{\Op(t)}$, yielding
\begin{equation}
\label{momentum}
    K_{\rm bulk}(t)\simeq \left. P_\tau\right|_\Sigma=-i\Delta\, \left. \partial_\tau \ell_0 \right|_\Sigma.
\end{equation}    
In AdS$_2$ the result is exact. Boundary time evolution acts in
the bulk as a boost with rapidity $2\pi t/\beta$, so $P_\tau=\Delta\cosh(2\pi t/\beta)$, reproducing $K=2\Delta\sinh^2(\pi t/\beta)$.

Away from AdS$_2$ the coordinate $\tau$ is defined by the same map, $\tan\tau=\sinh(2\pi t/\beta)/\cosh(2\pi z/\beta)$. In general $\partial_\tau$ is not a Killing vector, but every non-extremal horizon develops an
emergent Rindler (near-horizon AdS$_2$) symmetry~\cite{Jeong:2026iac}, and near the horizon $\partial_\tau$ becomes
the Kruskal time translation, $\partial_\tau\simeq\frac12(\partial_++\partial_-)$, where $x^\pm=\pm e^{2\pi(\pm t-z)/\beta}$. At late times the particle moves close to the horizon and \eqref{Kbulk} captures the leading exponential growth, which is universal,
$K(t)\simeq P_\tau \sim e^{2\pi t/\beta}$.

This geometric picture also helps explain the connection between the OTOC and Krylov complexity proposed in~\cite{Parker:2018yvk}. Near the horizon $K_{\rm bulk}\simeq\frac12(P_++P_-)$, where $P_\pm$ are the null momenta conjugate to $x^\pm$. Time evolution acts there as a boost, which rescales $P_\pm$ by $e^{\mp2\pi t/\beta}$. For holographic theories with Einstein gravity in the bulk, the OTOC is controlled by the growing component $P_-$ alone: an infalling particle shifts other particles along the horizon by an amount proportional to its null momentum, and $\lambda_{\rm OTOC}$ is maximal~\cite{Shenker:2013pqa,Maldacena:2015waa,Lin:2019qwu}. At late times the same component dominates $K_{\rm bulk}$, hence
$\lambda_{\rm OTOC}=\lambda_K=2\pi/\beta$, where $\lambda_K$ is the growth exponent of $K$.

The temporal momentum prescription \eqref{momentum} should be compared with the proper radial momentum prescription for the complexity growth rate
\cite{Caputa:2024sux,Fan:2024iop,He:2024pox,Aguilar-Gutierrez:2025kmw}, $\dot K\propto P_\rho$. Here $\rho$ is the proper radial coordinate increasing towards the horizon, $d\rho=\sqrt{-g_{tt}}\,dz$ in terms of the bulk metric.
In the exact
AdS$_2$ case both proposals are compatible, with $P_\tau=\Delta\cosh(2\pi t/\beta)$ and $P_\rho=\Delta\sinh(2\pi t/\beta)$.
Away from exact AdS$_2$ they are compatible only at late times, when $K$ is exponentially large.
Our approach clarifies the radial momentum prescription by fixing the proportionality coefficient,
\begin{equation}
\label{radial}
\begin{split}
&\frac{\beta}{2\pi}\dot K\simeq N P_\rho,\\
&N=\sqrt{-g_{\tau\tau}}\,\Big|_{\rm hor}=\frac{\beta}{4\pi}\lim_{z\to\infty}e^{2\pi z/\beta}\sqrt{-g_{tt}} .
\end{split}
\end{equation}
The constant $N$ is the ratio of the proper time at the horizon to the global time $\tau$. It is equal to one, $N=1$, in AdS$_2$. This constant is determined only by the $(t,z)$ components of the bulk metric, and does not change when the bulk geodesic carries momentum in directions other than $t,z$, e.g.\ transverse momentum or motion in internal directions as in~\cite{Nastase:2026lhz}.

\textit{Conclusions.}---The effective holographic description, the Krylov holography, developed in this work can help
analyze various aspects of the system's dynamics encoded in its two-point function. In many cases the late-time behavior is governed by the
spectrum of the quasinormal modes, which control the exponentially decaying tail of $C(t)$. The QNMs can be defined directly in the bulk by complexifying the two-sided geometry~\cite{Chen:2023hra}, which relates
$\omega_n^2$ to the eigenvalues of $-\partial_z^2+V$ with regular behavior at the future horizon~\cite{Horowitz:1999jd,Birmingham:2001pj,Kovtun:2005ev}.  Using our construction one can readily show  that in terms of the Krylov formalism this is equivalent to the numerical prescription
of~\cite{Teretenkov:2024uwm} of adding $i\epsilon\, n\,\delta_{nm}$ to the tridiagonal Liouvillian $\cL$ and then taking
$\epsilon\to0$.\footnote{This result was obtained in collaboration with Xiao-Liang Qi.}

The two-point functions considered in this work are those of free fields, 2d CFTs, and large $N$ holographic models. In the latter case, when the bulk geometry has a horizon, $f^2$ is a meromorphic function without zeros, and the infinite tower of QNMs fully determines $C(t)$~\cite{Dodelson:2023vrw,Barrat:2026jfg}.
A particularly interesting question would be to apply the Krylov formalism to holographic models at finite $N$, when, in infinite volume, bulk loops are expected to generate branch cuts of $f^2$ in addition to the QNM poles~\cite{Caron-Huot:2009kyg,Dodelson:2023vrw,Abbasi:2026rcc}. The two-point function \eqref{2pt} remains well-defined in this case, but the loops contribute a non-local self-energy to the bulk scalar equation, which is then no longer of the form \eqref{bulkeq}. On the other hand, we expect that the inverse scattering method applied to the exact $C(t)$ would  still yield a local effective potential $V$. The effective bulk then differs from the actual one, and it would be interesting to study this difference.
We leave this and many other interesting questions for the future.

\textit{Acknowledgments.}---We thank Juan Maldacena for discussions, and Victor Ivo, Xiao-Liang Qi and Haifeng Tang for collaboration at the early stages of this project. Appendix B is due to Victor Ivo, and the example in Appendix C is due to Haifeng Tang. 
A.D. is grateful to the Institute for Advanced Study where this project was initiated for hospitality.  A.D. acknowledges support from the NSF under grant 2609840.

\textit{Disclaimer.}---ChatGPT Astra 6.3 was instrumental in preparing the proof in Appendix E.

\section*{Appendices} 

\textit{Appendix A: Examples of effective bulk descriptions}---This appendix lists several explicit examples of the effective potentials $V$, as well as the bulk counterparts $\Psi_n$ of the Krylov basis operators. Unless stated otherwise we take $\beta=2\pi$. In every case $f^2$ is normalized by
$\int d\omega f^2=2\pi$, such that $C(0)=1$, and the near-boundary behavior is $V\simeq(\nu^2-\frac14)/z^2$ with $\Delta=\nu+\frac12$. The Lanczos coefficients $b_n$ start with $n=1$.

\emph{Exact AdS$_2$:} this is the case of a local operator of dimension $\Delta$ in a 2d CFT on the thermal cylinder. The theory is not necessarily holographic; since the thermal two-point function is universal, the effective bulk dual is always exact AdS$_2$,
\begin{gather}
\nonumber
C(t)=\cosh^{-2\Delta}(t/2),\qquad f^2=\frac{4^\Delta|\Gamma(\Delta+i\omega)|^2}{\Gamma(2\Delta)},\\
\nonumber
V=\frac{\Delta(\Delta-1)}{\sinh^2z},\qquad b_n=\tfrac12\sqrt{n(n+2\Delta-1)},\\
\nonumber
\cK=\Big(\frac{2\sinh z}{\cosh z+\cosh t}\Big)^\Delta,\quad
\Psi_0^{\rm AdS}=\Big(\frac{2\sinh z}{\cosh z+i\sinh t}\Big)^\Delta,\\
\kappa=\frac{4^\Delta\sqrt\pi\,\Gamma(\Delta+\frac12)}{2\Gamma(\Delta)} .
\label{appA:AdS2}
\end{gather}
The Krylov basis is most compact in the global coordinates, $\cosh R\,e^{i\tau}=(\cosh z+i\sinh t)/\sinh z$, $\sinh R=\cosh t/\sinh z$,
\begin{equation}
\label{PsiAdS}
\Psi_n^{\rm AdS}=i^n2^\Delta\sqrt{\frac{n!\,\Gamma(2\Delta)}{\Gamma(n+2\Delta)}}\;\frac{e^{-i(n+\Delta)\tau}}{\cosh^{\Delta}\!R}\,C_n^{(\Delta)}(\tanh R),
\end{equation}
where $C_n^{(\Delta)}$ are the Gegenbauer polynomials.
The QNMs are $\omega=-i(\Delta+m)$, $m=0,1,\dots$.

\emph{2d CFT on a line, at momentum $k$:} We consider the even part of a local Hermitian operator of conformal dimension $\Delta_\Op$ with fixed spatial momentum $k$,
$(\mathcal O_k+\mathcal O_{-k})/\sqrt{2}$.
Since the two-point function is even in the spatial separation,
the normalized correlator is the same as for the pair
$\mathcal O_k,\mathcal O_{-k}$.
This correlator is universal, and the effective bulk is the planar BTZ geometry at fixed momentum $k$, whether or not the CFT is holographic.
Here $\Delta=\Delta_\Op-\frac12$ is the effective dimension that controls the singularity of $C(t)$ at $t=\pm i\beta/2$, and
\begin{gather}
\nonumber
C_k(t)=\frac{\Gamma(2\Delta_\Op)}{2^{\Delta_\Op}|\Gamma(\Delta_\Op+ik)|^2}\int dx\,\frac{e^{-ikx}}{(\cosh t+\cosh x)^{\Delta_\Op}}\\
\nonumber
={}_2F_1\big(\Delta_\Op+ik,\Delta_\Op-ik;\Delta_\Op+\tfrac12;-\sinh^2\tfrac t2\big),\\
\nonumber
f^2=\frac{\Gamma(2\Delta_\Op)\big|\Gamma\big(\frac{\Delta_\Op+i(\omega+k)}2\big)\Gamma\big(\frac{\Delta_\Op+i(\omega-k)}2\big)\big|^2}{2\,\Gamma(\Delta_\Op)^2|\Gamma(\Delta_\Op+ik)|^2},\\
\nonumber
V=\frac{\nu^2-\frac14}{\sinh^2z}+\frac{k^2+\frac14}{\cosh^2z},\qquad\nu=\Delta_\Op-1,\\
b_n^2=\frac{n(n+2\Delta_\Op-2)\big[(n+\Delta_\Op-1)^2+k^2\big]}{(2n+2\Delta_\Op-3)(2n+2\Delta_\Op-1)} .
\end{gather}
These $b_n$ are the recursion coefficients of the continuous Hahn polynomials. In the global coordinates introduced above the variables separate, and up to normalization
\begin{gather}
\nonumber
\Psi_n\propto T_n(\tau)\,\frac{C_n^{(\Delta)}(\tanh R)}{\cosh^\Delta\!R},\qquad c=\tfrac12+ik,\\
T_n=\frac{(1+e^{-2i\tau})^{c}}{e^{i(n+\Delta)\tau}}\,{}_2F_1\big(c,n\!+\!\Delta\!+\!c;n\!+\!\Delta\!+\!1;-e^{-2i\tau}\big). \nonumber
\end{gather}
The matrix \eqref{Knm} is diagonal, and both $K^{\rm bulk}_{nm}$ and $A$ of \eqref{Kgrowth} can be found explicitly,
\begin{gather}
\nonumber
K^{\rm bulk}_{nm}=\delta_{nm}\frac{\chi_n^2+(n+\Delta)^2+k^2+\frac14}{2\chi_n},\\
\nonumber
\chi_n=2\left|\frac{\Gamma\big(\frac{n+1+\Delta_\Op+ik}2\big)}{\Gamma\big(\frac{n+\Delta_\Op+ik}2\big)}\right|^2,\\
A=\frac{\Gamma(\Delta_\Op+\frac12)^2\,|\Gamma(\Delta_\Op+\frac12+ik)|^2}{2\Delta_\Op\,\Gamma(\Delta_\Op)^2\,|\Gamma(\Delta_\Op+ik)|^2}.
\end{gather}
At large $n$ this gives $\delta K_{nn}=\frac{k^2+1/4}{2(n+\Delta)}+O(n^{-3})$. It vanishes at $n\to\infty$, hence $\delta K$ is compact, in agreement with \eqref{deltaK}. We have also checked that $A$, evaluated here from the integral in \eqref{Kgrowth}, is in full agreement with the late-time growth of $K(t)$ calculated numerically from the $b_n$ above. The QNMs are
$\omega=\pm k-i(\Delta_\Op+2m)$, $m=0,1,\dots$~\cite{Birmingham:2001pj}.

\emph{Free massless scalar in $d>3$ dimensions, $\Op(t)=\varphi(t,\vec{0})$}. The dimension is $\Delta=\frac{d-2}2$, and
\begin{equation}
f^2\propto{\omega|\omega|^{d-4}\over \sinh(\pi\omega)},\quad 
V=\frac{(d-2)(d-4)}{4z^2}.
\end{equation}
For general $d$ we are not aware of closed-form expressions for $b_n$, $\Psi_n$, and $K^{\rm bulk}_{nm}$. For $d=4$ this example coincides with AdS$_2$ with $\Delta=1$, and $K^{\rm bulk}_{nm}=(n+1)\delta_{nm}$. For $d>4$ the functions $\Psi_n$ with even $n$ have a static tail, $\Psi_n\to a_n z^{-(d-4)/2}$ at large $z$, and the corresponding matrix elements $K^{\rm bulk}_{nm}$ in \eqref{Knm} diverge. The divergent part of $K^{\rm bulk}_{nm}$ is proportional to $a_na_m$. The case of $d=6$ is special and can be solved analytically,
\begin{gather}
\nonumber
C=\frac{2-\cosh t}{\cosh^4(t/2)},\quad
\Psi_0=12\Big(\frac1z-\partial_z\Big)\frac{\sinh z}{\cosh z+i\sinh t},\\
b_n^2=\frac14\Big[(n+1)(n+2)+\frac{(-1)^{n-1}(2n+3)-1}{g_n}\Big],
\end{gather}
with $g_n=2\sum_{j\ {\rm odd}\le n+1}1/j$~\cite{Dymarsky:2021bjq}. The staggering of $b_n$ decays only logarithmically. The
functions $\Psi_n$ with even $n$ are
\begin{equation}
\Psi_n=6\sqrt{\frac{2}{n+2}}\Big(\frac1z-\partial_z\Big)\!\sum_{j=0,2,\dots}^{n}\frac{\Psi_j^{\rm AdS}}{\sqrt{j+1}},
\end{equation}
where $\Psi_j^{\rm AdS}$ are the AdS$_2$ functions \eqref{PsiAdS} with $\Delta=1$, while those with odd $n$ follow from \eqref{bulkLanczos}. The
static tail $\Psi_0\propto1/z$ at large $z$ makes the integral in \eqref{Kbulk} diverge. The divergent part does not depend on $t$, hence $K_{\rm bulk}$ is defined up to an additive
constant. With the divergent part subtracted, we find numerically $K_{\rm bulk}/K=1+O(1/t)$ at late times. The leading growth is the same,
$K_{\rm bulk}\simeq K\simeq e^t$, but for this horizonless geometry, even after the subtraction $K_{\rm bulk}-K$ is not necessarily bounded. The QNMs are $\omega=-im$, $m=1,2,\dots$. All of them come from the factor $\sinh(\beta\omega/2)$ in \eqref{f2}, while $a(\omega)\propto\omega^{-2}$ has no zeros. Hence in this case the QNMs carry no information about $V$.

\emph{Free massive scalar in $d$ dimensions, $\Op(t)=\varphi(t,\vec{0})$}. The dimension is $\Delta=\frac{d-2}2$, and
\begin{gather}
\nonumber
f^2\propto(\omega^2-m^2)^{\frac{d-3}2} {\theta(|\omega|-m)\over\sinh(\pi|\omega|)},\\
V=\frac{(d-2)(d-4)}{4z^2}+m^2,
\end{gather}
with $\omega|a|^2\to k|a|^2$, $|k|=\sqrt{\omega^2-m^2}$, in \eqref{f2}. The $b_n$ are persistently staggered,
$b_{\rm odd}-b_{\rm even}\to m$~\cite{Avdoshkin:2022xuw,Camargo:2022rnt,Hadad:2026cpl}.
The eventual Krylov complexity exponent is
$\lambda_K=2\pi/\beta$, while the staggering only produces a slow transient,
$\log K\simeq t-\frac32(\pi m)^{2/3}t^{1/3}$~\cite{Hadad:2026cpl}, and $K_{\rm bulk}$ shows the same behavior (for $m\leq\frac12$, after subtracting a $t$-independent divergence).
We are not aware of closed-form expressions for $b_n$ and $\Psi_n$ in this case.

\emph{AdS$_{d+1}$ black brane:} following~\cite{Festuccia:2005pi} we introduce $\mathfrak f=1-(r_h/r)^d$, $\beta=4\pi/(dr_h)$, and the tortoise coordinate $z=\int_r^\infty dr/(r^2\mathfrak f)$. For an operator of dimension $\Delta_\Op$ with spatial momentum $k$ one finds
\begin{equation}
V=\mathfrak f\Big[r^2\big(\nu^2-\tfrac14\big)+\frac{(d-1)^2r_h^d}{4r^{d-2}}+k^2\Big],\qquad\nu=\Delta_\Op-\frac d2,
\end{equation}
and $V\propto e^{-4\pi z/\beta}$ near the horizon. The effective dimension is $\Delta=\Delta_\Op-\frac{d-1}2$ for any $k$. In general $C(t)$ and $b_n$ are
only known numerically. 

\textit{Appendix B: Origin of the Klein--Gordon scalar product}---In this appendix we explain how the effective $1+1$ dimensional bulk and the scalar product \eqref{KG} emerge from the dimensional reduction of higher-dimensional black hole geometries. Consider a free scalar $\phi$ of mass $m$ in a $(d+1)$-dimensional static, nonextremal asymptotically AdS black hole background
(the AdS radius is set to one),
\begin{equation}
ds^2=-F(r)dt^2+\frac{dr^2}{F(r)}+r^2h_{ab}(x)dx^a dx^b .
\label{appB:metric}
\end{equation}
Here $h_{ab}$ is the metric on the $(d-1)$-dimensional transverse
space; for the planar AdS black brane, $h_{ab}=\delta_{ab}$
and $F(r)=r^2[1-(r_h/r)^d]$. Introduce the tortoise
coordinate $z=\int_r^\infty dr'/F(r')$, so that $z=0$ at the
boundary and $z=\infty$ at the horizon. The metric in the
$(t,z)$ directions is $F(r)(-dt^2+dz^2)$. At the horizon
$r=r_h$, the inverse temperature is $\beta=4\pi/F'(r_h)$.
Let $Y_I(x)$ be a real orthonormal basis of transverse harmonics,
with eigenvalues $-\nabla_h^2Y_I=\lambda_IY_I$ and
normalization\footnote{In the case of the brane the transverse space is non-compact and we use the box normalization for the associated plane wave modes.}
\begin{equation}
\int d^{d-1}x\sqrt h\,Y_IY_J=\delta_{IJ}.
\end{equation}

We can then expand the field as
\begin{equation}
\phi(t,z,x)=\frac{1}{s(z)}\sum_I Y_I(x)\chi_I(t,z),
\quad s(z)=r(z)^{(d-1)/2}.
\label{appB:reduction}
\end{equation}
The Klein--Gordon equation $(\Box-m^2)\phi=0$ then becomes
\begin{equation}
\begin{split}
(\partial_t^2-\partial_z^2+V_I)\chi_I&=0,\\
V_I(z)&=F(r)\left(m^2+\frac{\lambda_I}{r^2}\right)
+\frac{s''(z)}{s(z)} .
\end{split}
\label{appB:potential}
\end{equation}
Here $s''$ denotes the second derivative with respect to $z$.
Thus each harmonic defines an effective bulk of the form
\eqref{bulkeq}. We take standard quantization with
$\nu=\sqrt{d^2/4+m^2}>0$ and denote the dimension of the
original boundary operator by $\Delta_\Op=d/2+\nu$.
Near the boundary $r\simeq 1/z$, so the rescaled normalizable
field behaves as $\chi_I\sim z^{\Delta}$ with
$\Delta=\Delta_\Op-(d-1)/2=\nu+1/2$, in agreement with the
effective dimension in the main text. For the planar black
brane, $\lambda_I=k^2$ with $k$ the transverse momentum
magnitude. Substituting $F(r)=r^2\mathfrak f(r)$ into
\eqref{appB:potential}, one recovers the example in Appendix A:
\begin{equation}
V_I=\mathfrak f\left[r^2(\nu^2-\tfrac14)
+\frac{(d-1)^2r_h^d}{4r^{d-2}}+k^2\right],
\end{equation}
where $\mathfrak f=1-(r_h/r)^d$. 

The higher-dimensional Klein--Gordon product reduces directly to the one outlined in the main text.
On either exterior the radial measure 
is $r^{d-1}dr/F(r)$; the transverse harmonic integral gives
$\delta_{IJ}$, and the two factors of $s^{-1}$ cancel
$r^{d-1}$. Hence, for a fixed harmonic, the full product is
\begin{align}
(\chi_1,\chi_2)_{\rm KG}
&=i\int_0^\infty dz\,
\big[\chi_1^*\dot\chi_2-\dot\chi_1^*\chi_2\big]_R
\notag\\
&\quad-i\int_0^\infty dz\,
\big[\chi_1^*\dot\chi_2-\dot\chi_1^*\chi_2\big]_L ,
\label{appB:fullKG}
\end{align}
where the signs follow from the opposite time orientations of
the two exteriors. The dot denotes differentiation with respect
to the common Killing time $t$.

We next recover the spectral dictionary \eqref{f2}. From now on
we fix $I$ and suppress its label. We assume that the operator
$-\partial_z^2+V$ has no bound states, so that its spectrum $\omega^2>0$ is
continuous. (A bound state with $\omega^2<0$ would be a mode growing
exponentially with time, i.e.\ an instability of the scalar field.) Let $\psi_\omega(z)$ be the
real solution of the radial equation normalized to
$\psi_\omega\sim z^\Delta$ at $z=0$ and
$\psi_\omega\sim a(\omega)e^{-i\omega z}+{\rm c.c.}$ at the
horizon. The wavefunctions of the positive-norm
Hartle--Hawking modes on the two exteriors are
\begin{equation}
u_\omega^{R,L}(t,z)=
\frac{e^{-i\omega t\pm\beta\omega/4}\psi_\omega(z)}
{\sqrt{4\omega|a(\omega)|^2\sinh(\beta\omega/2)}} ,
\label{appB:HHmodes}
\end{equation}
where $\omega\in\mathbb R$, and the upper (lower) sign
refers to the right (left) exterior. The relative factor between the two sides follows
from regularity in the Hartle--Hawking state, or equivalently
from continuation by half of the Euclidean thermal circle.
For $\omega,\omega'>0$, the radial orthogonality relation is
\begin{equation}
\int_0^\infty dz\,\psi_\omega\psi_{\omega'}
=2\pi|a(\omega)|^2\delta(\omega-\omega') .
\label{appB:radialnorm}
\end{equation}
Using this in \eqref{appB:fullKG} gives
$(u_\omega,u_{\omega'})_{\rm KG}=2\pi\delta(\omega-\omega')$
for signed frequencies; the cross terms with opposite
frequencies vanish. The denominator in \eqref{appB:HHmodes}
is precisely the normalization required by the full product.

The Wightman function of the
rescaled field $\chi$ is therefore
\begin{equation}
G_\chi^+(t,z;t',z')=
\int\frac{d\omega}{2\pi}\,u_\omega(t,z)u_\omega(t',z')^* ,
\label{appB:Wightman}
\end{equation}
with the exterior of each point chosen as appropriate.
The boundary operator in the fixed harmonic is
\begin{equation}
\Op(t)=\mathcal N\lim_{z\to0}z^{-\Delta}\chi(t,z) ,
\label{appB:boundarylimit}
\end{equation}
where $\mathcal N=2\nu$ in the usual canonical holographic
normalization, up to an overall rescaling of the operator.
This is just the usual boundary limit of the higher-dimensional
field, since its projection
is $\phi_I=\int d^{d-1}x\sqrt h\,Y_I\phi=\chi/s$, with $s\simeq z^{-(d-1)/2}$, and
$\Delta_\Op=\Delta+(d-1)/2$. Taking the two points to the right and left asymptotic boundaries, respectively, the two thermal factors cancel
and the two-sided correlator of \eqref{2pt} becomes
\begin{equation}
C(t)=\int\frac{d\omega}{2\pi}\,e^{-i\omega t}
\frac{\mathcal N^2}{4\omega|a(\omega)|^2
\sinh(\beta\omega/2)} .
\label{appB:boundary2pt}
\end{equation}
This gives \eqref{f2} with $\kappa=\mathcal N^2/4$.
Moreover, the same normalizable modes reconstruct the rescaled
field at every $z$, so that \eqref{HKLL} holds with
$\hat\phi=\mathcal N\chi$.

Finally, consider a boundary operator $X$ in the Krylov
space. As a state in the thermofield double Hilbert space
it is represented by the matrix
$|X\big)=\rho^{1/4}X\rho^{1/4}$, as in the main text.
Equivalently, it is obtained by acting on the thermofield
double state $|{\rm HH}\big)=\rho^{1/2}$ with $X_R(i\beta/4)$. The trace in
\eqref{map} is then the one-particle wavefunction
\begin{equation}
\Psi_X(t,z)=\mathcal N\big({\rm HH}|\chi(t,z)|X\big) ,
\label{appB:statemap}
\end{equation}
where the thermofield double state $|{\rm HH}\big)$, which belongs to the same
doubled Hilbert space, is dual to the Hartle--Hawking vacuum, and
$|X\big)$ is identified with the corresponding bulk state.

The origin of the inner product is now immediate. For a
canonically normalized free field, insertion at a bulk point
prepares a wavefunction equal to the Wightman function with
one argument fixed. The Klein--Gordon overlap of two such
wavefunctions is the Wightman function between the insertion
points, by orthonormality of the modes. For example, denoting
the bulk points by $q$ and $q'$, one has
\[
\big(G_\chi^+(\cdot,q),G_\chi^+(\cdot,q')\big)_{\rm KG}
=G_\chi^+(q,q').
\]
This remains true
after taking boundary limits, smearing, or continuing the
insertions to the Euclidean section. In particular, since
the Krylov states are one-particle states in the linearized
bulk theory, \eqref{appB:statemap} and mode orthonormality
give
\begin{equation}
(\Psi_X,\Psi_Y)_{\rm KG}
=\mathcal N^2(X|Y)=4\kappa(X|Y).
\label{appB:stateKG}
\end{equation}
For Hermitian operators, the wavefunctions in the left and
right exteriors are complex conjugates. It follows from
\eqref{appB:fullKG} that half of the full product equals
the real part of the right-exterior integral, yielding
exactly \eqref{KG}.

\textit{Appendix C: Horizon geometry is sensitive to all $b_n$}---Let us  first explain how $V$ encodes the curvature at the horizon. We define the effective two-dimensional metric to be
\begin{equation}
\label{appC:metric}
ds^2=\frac{V(z)}{\Delta(\Delta-1)}\,(-dt^2+dz^2),
\end{equation}
such that \eqref{bulkeq} is the equation of motion of a minimally coupled scalar of mass $m^2=\Delta(\Delta-1)$. Near the boundary this is AdS$_2$ of unit radius. For a smooth horizon at temperature $1/\beta$ the large-$z$ expansion of the potential is
\begin{equation}
V=v_1e^{-4\pi z/\beta}+v_2e^{-8\pi z/\beta}+\dots,
\end{equation}
and the Ricci scalar at the horizon is fixed by the first two terms,
\begin{equation}
\label{appC:R}
R_{\rm h}=-\Big(\frac{4\pi}{\beta}\Big)^2\Delta(\Delta-1)\,\frac{v_2}{v_1^2}.
\end{equation}
The asymptotic behavior of $b_n$ determines only the decay rate of $V$, i.e.~the temperature, while the coefficients $v_1$ and $v_2$ depend on all $b_n$.

To illustrate this, we start with the exact $b_n$ for AdS$_2$ with $\Delta=2$ and $\beta=2\pi$, and change only the first two of them,
\begin{equation}
b_1^2=1+\varepsilon,\; b_2^2=\frac{5}{2(1+\varepsilon)},\;
b_n^2=\frac{n(n+3)}4\;(n\geq3),
\end{equation}
with $\varepsilon>-1$. Applying the inverse scattering method \eqref{GL}, to the leading order in $\varepsilon$ we find
\begin{equation}
\begin{split}
V_\varepsilon(z)={}&\frac{2}{\sinh^2z}+\varepsilon\big(32y-240y^2\\
&\qquad+420y^3-210y^4\big)+O(\varepsilon^2).
\end{split}
\end{equation}
where $y=1/\cosh^2z$. For $-0.06<\varepsilon<0.457$ the potential is positive at all $z$ and decays as $e^{-2z}$, hence the temperature of the horizon does not change. The coefficient in front is
\begin{equation}
v_1=8\,\frac{3+51\varepsilon+17\varepsilon^2}{3+3\varepsilon+\varepsilon^2}=8+128\varepsilon+O(\varepsilon^2).
\end{equation}
In this range $v_1>0$ and the metric \eqref{appC:metric} has a regular horizon. Its curvature \eqref{appC:R} is
\begin{equation}
R_{\rm h}=-2+
\frac{96\varepsilon(6+\varepsilon)}{1+F_2\,\varepsilon(6+\varepsilon)}
\left(\frac{3+3\varepsilon+\varepsilon^2}{3+51\varepsilon+17\varepsilon^2}\right)^2,
\end{equation}
where $F_2=67/3-32\log 2$. At $\varepsilon=0$ this is the AdS$_2$ value $R_{\rm h}=-2$, but already at $\varepsilon\simeq0.004$ the curvature changes sign.

\begin{figure}[t]
\centering
\includegraphics[width=\columnwidth]{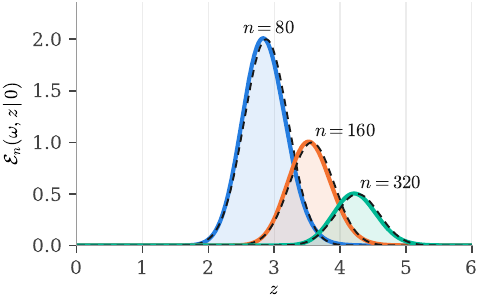}
\caption{Energy density ${\mathcal E}_n(\omega,z\,|\,0)$ of the smeared function \eqref{appE:smeared} in AdS$_2$ with $\Delta=1$, for $\delta=3$ and $\omega=\delta^2=9$. Solid lines: exact result. Dashed lines: \eqref{appE:packet}. When $n$ increases by a factor of $2$ the packet moves by $\ln2$ and its height decreases by a factor of $2$, while its width does not change.}
\label{fig:packets}
\end{figure}

\textit{Appendix D: Krylov index $n$ versus the bulk coordinate $z$}---In the construction of~\cite{Dodelson:2025rng} the bulk is discrete: the radial coordinate is the position $n$ on the Krylov chain, with $n\sim e^{2\pi z/\beta}$ near the horizon. In our approach the site $n$ corresponds to the function $\Psi_n(t,z)$, which is not localized in $z$. The reason is that $\Psi_n$ includes all frequencies $0<\omega\lesssim n$ (we take $\beta=2\pi$), and different frequencies are located at different $z$.
To see the relation between $n$ and $z$ we introduce the smeared function, which includes only the frequencies close to $\omega$ and only the times close to $t$, 
\begin{equation}
\label{appE:smeared}
\Psi_n(\omega,z\,|\,t)=\int\! dt'\,e^{i\omega(t'-t)-\delta^2(t'-t)^2/2}\,\Psi_n(t',z).
\end{equation}
As a function of $t$ and $z$ it solves \eqref{bulkeq}. Its energy density ${\mathcal E}_n(\omega,z\,|\,t)$ is defined as in \eqref{Kbulk}, with the derivatives taken with respect to $t$ and $z$.
When $V$ has a horizon and $n\gg\omega\gg1$, with $\delta \sim \omega^{1/2}$, the energy density is a sum of two packets, which move with the speed of light toward the horizon and away from it. At $t=0$ the packets coincide, and
\begin{equation}
\label{appE:packet}
\begin{split}
&{\mathcal E}_n(\omega,z\,|\,0)\simeq\frac{8\kappa\,\omega^2}{n\sqrt{\omega^2+\delta^4}}\exp\!\left[-\frac{(z-\ln\frac{2n}{\omega})^2}{\Delta z^2}\right],\\
&\Delta z^2=\frac1{\delta^2}+\frac{\delta^2}{\omega^2},
\end{split}
\end{equation}
see Fig.~\ref{fig:packets}. This can be derived analytically for AdS$_2$, and we checked it numerically for the AdS$_5$ black brane. Hence for a given $\omega$ the site $n$ is located at $z=\ln(2n/\omega)$, i.e.~at $n\simeq\omega\,e^{z}/2$.

The parameter $\delta$ should be the same for all $n$. The first term in $\Delta z^2$ is due to the finite duration of smearing $1/\delta$, during which the packet moves with the speed of light. The second one is due to the finite resolution in frequency $\delta$, since the location of the packet depends on $\omega$. The optimal choice is therefore $\delta=\sqrt{\omega}$, when $\Delta z=\sqrt{2/\omega}$ is minimal. The packet determines $n$ with the relative accuracy $\Delta n/n\simeq\Delta z$, which is high when $\omega$ is much larger than the temperature.

The frequency is also present in the relation between $n$ and $z$ in the construction of~\cite{Dodelson:2025rng}. There $dz=dn/(2b_n)$, which is valid for $n\gg\omega$. At finite $\omega$ a wave propagates along the Krylov chain with the velocity $dn/dz=\sqrt{4b_n^2-\omega^2}$, starting from the site where $2b_n=\omega$, which leads to the same offset, $z\simeq\ln n+\ln(2/\omega)$.

The propagation along the chain also explains why $K^{\rm bulk}_{nn}\simeq n$ at large $n$. Since $2b_n\simeq n$, integrating $dn/dz$ gives $n\simeq\omega\cosh z$, also for $\omega$ of order $n$. Hence at $t=0$ the function $\Psi_n$ near the point $z$ oscillates in time with the frequency $\omega\simeq n/\cosh z$. In the WKB approximation its energy density, averaged over several wavelengths, is equal to $\omega$ times the Klein--Gordon density. The factor $\cosh z$ in \eqref{Knm} cancels the dependence of $\omega$ on $z$, and
\begin{equation}
\label{appE:Knn}
K^{\rm bulk}_{nn}\simeq\frac1{2\kappa}\int_0^\infty\!dz\,\underbrace{\omega\cosh z}_{\simeq\,n}\;i\big(\Psi_n^*\dot\Psi_n-{\rm c.c.}\big)=n,
\end{equation}
where we used the normalization \eqref{bulkLanczos}. The rigorous proof of \eqref{deltaK} is given in Appendix E.

The same picture gives the WKB approximation for the coefficient $A$ in \eqref{Kgrowth}. The component of $\Op$ with the frequency $\omega$ has the weight $f^2d\omega/(2\pi)$. By \eqref{K}, at large $z$ its part moving toward the horizon is proportional to $a^*(\omega)e^{-i\omega(t-z)}$. When $|\omega|\gg1$ the corresponding wave packet is located where the phase of this expression is stationary with respect to $\omega$, i.e.~at $z=t-u(\omega)$ with $u=-d\arg a/d\omega$. In terms of the Krylov chain this is $n\simeq|\omega|\,e^{t-u(\omega)}/2$. Averaging $n$ over all frequencies gives
\begin{equation}
\label{appE:AWKB}
A\simeq\int_{-\infty}^\infty\frac{d\omega}{4\pi}\,|\omega|f^2(\omega)\,e^{-u(\omega)}.
\end{equation}
This approximation is justified for $\Delta\gg1$, when typical $|\omega|$ are large. It also follows from \eqref{Kgrowth} if one expands $\log a(\omega+i/2)$ to linear order in the shift.

\textit{Appendix E: Krylov complexity and the horizon}---We prove \eqref{bnhor}, \eqref{deltaK} and \eqref{Kgrowth}. We set $\beta=2\pi$ and assume
\begin{equation}
\label{appC:V}
 V=\frac{\Delta(\Delta-1)}{\sinh^2 z}+q(z),\qquad \Delta>\tfrac12,
\end{equation}
where $q\in C^2([0,\infty))$ and $q,q',q''=O(e^{-2z})$ at large $z$. We assume that $-\partial_z^2+V$ has no bound states and that the regular solution at $\omega=0$ is unbounded at infinity (no zero-energy resonance). These conditions hold for the AdS black brane with $\nu\geq\tfrac12$, for which $V>0$.

Let $X=\sum_n c_n\Op_n$ be a finite Hermitian combination, represented by the polynomial $p$ such that $X=p(-i\partial_t)\Op(t)|_{t=0}$. We have $p(-\omega)=p(\omega)^*$ for real $\omega$, and the inner product has measure $d\sigma=f^2d\omega/(2\pi)$. Let $M_X(t)$ be the weighted energy \eqref{Kbulk} of $\Psi_X$. Thus $M_\Op=K_{\rm bulk}$ and by \eqref{Knm}
\[
 M_X(0)=\sum_{n,m}c_n c_m K^{\rm bulk}_{nm}.
\]
We will compute the sum of the two horizon coefficients $A_\pm[p]=\lim_{t\to\infty}e^{-t}M_X(\pm t)$ in two ways.

To see the idea, write \eqref{bulkeq} as the wave equation on the auxiliary AdS$_2$ metric $ds^2=(-dt^2+dz^2)/\sinh^2z$ with mass squared $m_{\rm eff}^2(z)=V(z)\sinh^2z$. Here the metric is fixed and the mass depends on $z$. This is different from Appendix~C, where the mass is constant and the metric \eqref{appC:metric} depends on $V$. For $q=0$ the mass is constant and the Killing vectors
\[
 \xi_\pm=e^{\pm t}(\cosh z\,\partial_t\pm\sinh z\,\partial_z)
\]
give the conserved charges $e^{\pm t}(M_X\mp\dot M_X)$. Thus $M_X$ is a linear combination of $e^t$ and $e^{-t}$. Together with the AdS$_2$ result in the main text this gives
\[
 M_X(0)=A_+[p]+A_-[p]=(X|\hat K+\Delta|X).
\]
For general $q$ we will show that each equality holds up to a compact quadratic form. We prove the first by evolving the bulk energy and the second by expressing the horizon coefficients in the Krylov basis.

\emph{Horizon amplitudes.} At large $z$ the regular solution is $\psi_\omega\simeq a(\omega)e^{-i\omega z}+a(-\omega)e^{i\omega z}$. We define
\begin{equation}
\label{appC:D}
 D(\omega)=i\sqrt{\frac{\kappa}{\pi}}\,
 \frac{\Gamma(1-i\omega)}{\omega a(\omega)},\qquad f^2=|D|^2\quad(\omega\in\R).
\end{equation}
The exponential tail of $V$ makes the Jost function $J(\omega)=-2i\omega a(\omega)$ analytic for $\operatorname{Im}\omega>-1$. Our spectral assumptions and flux conservation exclude zeros for $\operatorname{Im}\omega\geq0$. We collect the estimates needed for the contour shifts at the end.

Near the horizon the wave splits into two packets. For $z\geq1$, uniformly in $t$,
\begin{align*}
 (\dot\Psi_X,\Psi_X')={}&(1,-1)F(t-z)+(1,1)G(t+z)\\
 &+O((1+z)e^{-2z}).
\end{align*}
By \eqref{f2}, \eqref{map} and \eqref{K}, in the convention of \eqref{2pt},
\[
 \widehat F(\omega)=\frac{-i\kappa e^{\pi\omega/2}p(\omega)}
 {a(\omega)\sinh(\pi\omega)} .
\]
For $\widehat G$ replace $a(\omega)$ by $a(-\omega)$. The time derivative cancels the zero-frequency pole of each plane wave. For the undifferentiated field and the error term we combine the two waves before taking $\omega\to0$, giving $\Psi_X=O(1+z)$ and the stated error (see below).

Fix $\frac12<\eta<1$. Shifting the contours by $+i\eta$ for $F$ and $-i\eta$ for $G$ gives $F(u)=O(e^{\eta u})$ for $u<0$ and $G(u)=O(e^{-\eta u})$ for $u>0$. The cross terms cancel in $|\dot\Psi_X|^2+|\Psi_X'|^2$. As $t\to\infty$, only the infalling packet $F(t-z)$ survives in $e^{-t}M_X(t)$. Indeed the error and potential terms have bounded weighted integrals, and the energy density near $z=0$ is uniformly $O(z^{2\Delta-2})$.

For fixed $u=t-z$, $e^{-t}\cosh z\to e^{-u}/2$. Multiplying $F(u)$ by $e^{-u/2}$ shifts its Fourier argument by $i/2$. Using \eqref{appC:D} we obtain
\[
 |\widehat F(\omega+\tfrac i2)|^2
 =\kappa(1+\tanh\pi\omega)|(Dp)(\omega+\tfrac i2)|^2 .
\]
The last modulus is even, so the odd term integrates to zero. Plancherel gives
\begin{equation}
\label{appC:A}
\begin{split}
 A_+[p]&=\frac1{2\kappa}\int_\R du\,e^{-u}|F(u)|^2\\
 &=\frac12\int_\R\frac{d\omega}{2\pi}
 \left|D(\omega+\tfrac i2)p(\omega+\tfrac i2)\right|^2 .
\end{split}
\end{equation}
Time reversal replaces $p(\omega)$ by $p(-\omega)$. Thus $A_-[p]$ has the same integral with $p(\omega-i/2)$ in place of $p(\omega+i/2)$. The argument of $D$ is unchanged. For $p=1$ both coefficients equal $A$ in \eqref{Kgrowth}, since
\[
 |D(\omega+\tfrac i2)|^2=\frac{\kappa}{\cosh(\pi\omega)\,|a(\omega+\tfrac i2)|^2}.
\]

\emph{From the horizons to the initial slice.} Differentiating \eqref{Kbulk} twice and integrating by parts using \eqref{bulkeq} gives
\begin{equation}
\label{appD:R}
\begin{split}
 \ddot M_X-M_X&=-R_X,\qquad
 R_X=\frac1{2\kappa}\int_0^\infty dz\,\mathcal R|\Psi_X|^2,\\
 \mathcal R&=\frac{(m_{\rm eff}^2)'}{\sinh z}
 =2q\cosh z+q'\sinh z .
\end{split}
\end{equation}
The surface term at zero is $O(z^{2\Delta-1})$. As the packet falls towards the horizon the weight in $M_X$ grows as $e^z$, while $\mathcal R=O(e^{-z})$. The same mass derivative will enter the frequency shift below.

In fact $R_X$ is a compact form. On bounded frequency intervals the map $p\mapsto|\mathcal R|^{1/2}\Psi_X(t,\cdot)$ into $L^2(dz)$ is Hilbert--Schmidt since $\psi_\omega=O(1+z)$ there. On $|\omega|>L\gg1$ its squared norm is $O(1/L)$ by \eqref{appB:radialnorm} applied to each frequency sign and $|a|^2 f^2 e^{\pi\omega}=O(1/|\omega|)$ from \eqref{f2}. Thus the frequency cutoffs converge in operator norm.

Solving \eqref{appD:R} with the two limits above gives
\begin{equation}
\label{appC:M}
 M_X(t)=e^tA_+[p]+e^{-t}A_-[p]
 +\frac12\int_\R ds\,e^{-|t-s|}R_X(s).
\end{equation}
The integral is compact for fixed $t$, since $R_X(s)$ is the form at zero conjugated by $e^{-i\omega s}$ and hence norm continuous in $s$.

\emph{From the horizons to the Krylov basis.} To see how the two half-shifts in \eqref{appC:A} combine, write $p^*(\omega)=\overline{p(\bar\omega)}$. The product $p^*(\omega-i/2)p(\omega+i/2)$ becomes $p^*(\omega)p(\omega+i)$ upon shifting the contour up by $i/2$. For $A_-$ we shift down by $i/2$. Using $D(-\bar\omega)=\overline{D(\omega)}$ gives $A_\pm[p]=(p|T_\pm p)$, where $T=T_++T_-$ and
\begin{equation}
\label{appC:T}
\begin{split}
 (T_\pm p)(\omega)&=\tfrac12 B(\pm\omega)p(\omega\pm i),\\
 B(\omega)&=D(\omega+i)/D(\omega).
\end{split}
\end{equation}
Both $T_\pm$ are symmetric on polynomials. Write $B(\omega)=\Delta-i\omega+E(\omega)$, where $E$ vanishes in exact AdS$_2$. At the end we show that for $\operatorname{Im}\omega\geq-\eta$ and $r=|\omega|\gg1$,
\[
 E(\omega)=\frac{iQ}{2\omega}+O(r^{-2}\log r),
 \quad Q=\int_0^\infty q\,dz .
\]
The ratio $B=(1-i\omega)J(\omega)/J(\omega+i)$ is analytic there. Subtracting $iQ/[2(\omega+i)]$ from $E$ leaves an integrable remainder on $\operatorname{Im}\omega=-\eta$. Cauchy's formula therefore writes $E$ as $\int d\gamma(\zeta)/(\omega-\zeta)$ with a finite complex measure on this line and one atom at $-i$.

Let $p_n$ be the real orthonormal polynomials for $d\sigma$, so that $\Op_n$ corresponds to $i^np_n$ and $\hat Kp_n=np_n$. By symmetry we need only $T_{mn}$ for $m\geq n$. The part of $T$ obtained by setting $E=0$ maps $\omega^n$ to $(n+\Delta)\omega^n$ plus lower powers. It therefore contributes $(n+\Delta)\delta_{mn}$ in this triangle.

For a single pole of $E$ in $T_+$, polynomial division gives
\begin{equation}
\label{appD:pole}
\begin{split}
 \int d\sigma\,\frac{p_m(\omega)p_n(\omega+i)}{\omega-\zeta}
 &=r_m(\zeta)p_n(\zeta+i),\\
 r_m(\zeta)&=\int\frac{p_m(\omega)\,d\sigma}{\omega-\zeta}.
\end{split}
\end{equation}
The polynomial quotient has degree $<m$ and drops out by orthogonality. Without the shift this is the lower triangle of the resolvent $(\omega-\zeta)^{-1}$. Its rectangular blocks $m\geq l\geq n$ have rank one and norm at most $1/|\operatorname{Im}\zeta|$. The discrete Hardy inequality thus bounds the triangular matrix by $2/|\operatorname{Im}\zeta|$.

The shift multiplies column $n$ by $p_n(\zeta+i)/p_n(\zeta)$. Since $\operatorname{Im}\zeta<-\frac12$, the shift brings $\zeta$ closer to every real zero of $p_n$. For fixed $\zeta$ each zero in a bounded interval contributes a factor uniformly below one. The number of such zeros diverges. Indeed the exponential tails of $d\sigma$ imply completeness and moment determinacy, so Gaussian quadrature on the zeros converges weakly to $d\sigma$. Each of arbitrarily many disjoint open subintervals must eventually contain a zero.

The column factors tend to zero and hence define a compact diagonal operator. This makes \eqref{appD:pole} compact. The uniform bound $2/\eta$ permits integration over $\gamma$. Including $T_-$ by reflection and restoring the other triangle by symmetry gives
\begin{equation}
\label{appC:TK}
 T=\hat K+\Delta+\mathcal C,\qquad\mathcal C\ \text{compact}.
\end{equation}
Setting $t=0$ in \eqref{appC:M} and restoring the phases $i^n$ now proves \eqref{deltaK}.

\emph{Late-time growth.} The state $\Op(t)$ corresponds to $u_t(\omega)=e^{i\omega t}$. The same contour shifts give $(p_n|Tu_t)=(Tp_n|u_t)$. Since $Tu_t\in L^2(d\sigma)$, \eqref{appC:TK} then implies $u_t\in{\rm Dom}\,\hat K$. The shifts in \eqref{appC:T} multiply $u_t$ by $e^{\mp t}$, so
\[
 K(t)+\Delta+(u_t|\mathcal C u_t)=(u_t|Tu_t)=2A\cosh t .
\]
A compact operator can be approximated in norm by keeping finitely many Krylov sites. The amplitude on each fixed site vanishes at late times by the Riemann--Lebesgue lemma. This also holds for $\dot u_t=i\omega u_t$, so the compact term and its derivative vanish. This proves \eqref{Kgrowth}. Applying the same argument to $R_\Op(s)$ in \eqref{appC:M} gives $K_{\rm bulk}-K\to\Delta$.

\emph{Lanczos coefficients.} Since $[\omega,T_+]=-iT_+$ and multiplication by $\omega$ is tridiagonal, summing the first $n$ diagonal elements of the commutator leaves only the link between sites $n-1$ and $n$,
\[
 2b_n\operatorname{Im}(T_+)_{n,n-1}=-\sum_{j<n}(T_+)_{jj}.
\]
The two highest powers in $(\Delta-i\omega)p_n(\omega+i)$, parity and compactness of the lower-triangular correction give $(T_+)_{nn}=(n+\Delta)/2+o(1)$ and $(T_+)_{n,n-1}=-ib_n/2+o(1)$. Hence $b_n^2+o(b_n)=n(n+2\Delta-1)/4+o(n)$, which first gives $b_n=O(n)$ and then \eqref{bnhor}.

\emph{The frequency shift.} To compute $E$, act with $\xi_+$ on a single mode. The factor $e^t$ shifts $\omega$ to $\omega+i$, giving $\xi_+(e^{-i\omega t}\psi_\omega)=e^{-i(\omega+i)t}\tilde\psi_\omega$ with
$\tilde\psi_\omega=\sinh z\,\psi_\omega'-i\omega\cosh z\,\psi_\omega$.
Since $\xi_+$ commutes with the AdS$_2$ wave operator, only its action on $m_{\rm eff}^2(z)$ remains,
\[
 [\partial_z^2+(\omega+i)^2-V]\tilde\psi_\omega=\mathcal R\,\psi_\omega .
\]
Compare $\tilde\psi_\omega$ with $\psi_{\omega+i}$. At the boundary $\tilde\psi_\omega\sim(\Delta-i\omega)z^\Delta$. At the horizon the coefficient of $e^{-i(\omega+i)z}$ is $-i\omega a(\omega)=B(\omega)a(\omega+i)$. For constant mass, regularity forces $\tilde\psi_\omega=(\Delta-i\omega)\psi_{\omega+i}$, so $B=\Delta-i\omega$. For general $q$ the same $\mathcal R$ as in \eqref{appD:R} controls the difference $E$.

Let $h_\omega\sim e^{i\omega z}$ be the infalling solution. Then $h_\omega\psi_\omega'-h_\omega'\psi_\omega=J(\omega)$. Integrating the derivative of $h_{\omega+i}\tilde\psi_\omega'-h_{\omega+i}'\tilde\psi_\omega$ for real $\omega$ and continuing analytically gives
\[
 E(\omega)=\frac{\int_0^\infty dz\,\mathcal R\,h_{\omega+i}\psi_\omega}
 {J(\omega+i)},\qquad \operatorname{Im}\omega>-1 .
\]
\emph{Scattering estimates.} Integrating from the horizon gives the Volterra equation, as in Eq.~(C.10) of~\cite{Dodelson:2023vrw},
\[
 h_\omega(z)=e^{i\omega z}+\int_z^\infty\!ds\,
 \frac{\sin[\omega(s-z)]}{\omega}V(s)h_\omega(s).
\]
For real $\omega$ and $z\geq1$ this gives $e^{-i\omega z}h_\omega-1=O(e^{-2z})$ also after one $z$ or $\omega$ derivative or both. Combining $a(\omega)h_{-\omega}+a(-\omega)h_\omega$ at zero frequency costs at most a factor $1+z$, as used above.

Now let $r=|\omega|\gg1$, $b=\operatorname{Im}\omega\geq-\eta$ and take $\operatorname{Re}\omega\geq0$ by reflection. For $rz\geq1$,
\begin{align*}
 \psi_\omega&=c_\Delta\omega^{-\Delta}\left[\cos(\omega z-\tfrac{\pi\Delta}2)
 +O\!\left(\frac{1+z^{-1}}r e^{|b|z}\right)\right],\\
 h_\omega&=e^{i\omega z}[1+O(1/(rz))]\qquad (b\geq0),
\end{align*}
where $c_\Delta=2^\Delta\Gamma(\Delta+\tfrac12)/\sqrt\pi$. The second estimate follows by factoring out $e^{i\omega z}$ and iterating the Volterra equation. For the first, compare with the Bessel solution before \eqref{GL}.

On $rz\leq1$ rescaling by $r$ makes $V-V_0$ an $O(r^{-2})$ perturbation. Variation of constants with endpoint powers $\Delta,1-\Delta$ gives $\psi_\omega=O(z^\Delta)$ for $b\geq-\eta$, and $h_\omega=O((rz)^{1-\Delta})$ when $b\geq0$. At $z=1/r$ the data $(\psi_\omega,\psi_\omega'/r)$ differ from the Bessel data by $O(r^{-\Delta-2})$. Beyond this point the free sine kernel and Gronwall's inequality bound the difference by $O(r^{-\Delta-1}e^{|b|z})$, since $V-V_0$ is integrable and $\int_{1/r}^\infty |V|\,dz=O(r)$. The Bessel asymptotics give the result. A $z$ derivative costs a factor $r$ in the errors, so the Wronskian at $z=1$ gives $J(\omega)=c_\Delta(-i\omega)^{1-\Delta}[1+O(1/r)]$ for $b\geq0$.

The region $rz<1$ contributes $O(r^{-2})$ to $E$. Inserting the estimates elsewhere gives
\[
 E=\frac{i}{2\omega}\int_0^\infty dz\,e^{-z}\mathcal R
 (1+e^{2i\omega z-i\pi\Delta})+O\!\left(\frac{\log r}{r^2}\right).
\]
The error for $z\geq1/r$ is bounded in the integrand by a constant times $r^{-2}(1+z^{-1})e^{-2(1-\eta)z}$. The oscillatory integral is $O(1/r)$ by parts, since $(e^{-z}\mathcal R)'=O(e^{-2z})$. Finally $e^{-z}\mathcal R=q+(e^{-z}\sinh z\,q)'$, so the nonoscillatory integral equals $Q$ as claimed.

\bibliography{paper}

\end{document}